\documentclass[letterpaper, 10 pt, conference]{ieeeconf}
\IEEEoverridecommandlockouts
\usepackage{cite}
\usepackage{amsmath}
\usepackage{amssymb}
\usepackage{algorithm}
\usepackage{algpseudocode}
\usepackage{amsmath,amssymb,amsfonts}
\usepackage{mathtools}
\usepackage{graphicx}
\usepackage{textcomp}
\usepackage{xcolor}
\usepackage{tcolorbox}
\usepackage{booktabs}
\usepackage{geometry}
\usepackage{booktabs}   
\usepackage{multirow}   
\usepackage{makecell}   
\usepackage{hyperref}
\usepackage[flushleft]{threeparttable}
\def\BibTeX{{\rm B\kern-.05em{\sc i\kern-.025em b}\kern-.08em
    T\kern-.1667em\lower.7ex\hbox{E}\kern-.125emX}}
\begin{document}

\title{\LARGE \bf Integrated EV Charging Infrastructure Planning and Scheduling via Priority-Based Control and Improved Column Generation
\\
}

\author{Yifu~Ding,
        Xinling Li,
        Thomas~Magnanti
        }

\maketitle

\begin{abstract}

We study an integrated charging infrastructure planning and scheduling problem for battery electric vehicle (BEV) fleets across multiple charging zones. To model fleet charging operations, we construct a time-expanded network for each vehicle, where feasible paths represent charging schedules that capture driving activities, charging decisions, state-of-charge (SoC) dynamics, and an SoC-based priority rule for allocating shared charging resources among competing vehicles. We develop a column generation (CG) framework that jointly optimizes charging infrastructure deployment and vehicle scheduling. We formulate the CG pricing problem as a resource-constrained shortest-path problem and solve it using dynamic programming (DP) with dominance pruning. To efficiently recover integer solutions, we propose a windowed integer recovery approach with SoC guarantees that iteratively re-optimizes vehicle charging schedules over windowed columns to construct high-quality feasible schedules. We evaluate the proposed framework using GPS data from 189 light-duty trucks across eight charging zones at an industrial site. Numerical results show that stricter individual and fleet-level waiting-time constraints significantly increase charging counts, whereas the proposed SoC-based priority rule reduces high-SoC charging events by approximately 50\%. Moreover, the proposed windowed integer recovery approach reduces the LP optimality gap by up to 10\% compared to whole-horizon integer recovery for 39-day planning instances, equivalent to a 5-54 charger-count reduction.

\textbf{Keywords:} Charging infrastructure planning, column generation, time-expanded network, priority-based scheduling
\end{abstract}

\section{Introduction}

\subsection{Background}
Many industrial sites, including mining operations and logistics platforms, rely on diesel-powered light-duty trucks for transportation. In 2022, light-duty trucks were the largest source of greenhouse gas (GHG) emissions in the U.S. transportation sector, accounting for 58\% of total GHG emissions \cite{us_epa_facts_2024}. Battery electric vehicles (BEVs) have emerged as a key technology for decarbonizing these fleets. Currently, BEV charging infrastructure is broadly categorized into two types. The first consists of Level 1 and Level 2 alternating current (AC) chargers (hereafter referred to as slow chargers), which typically require between four hours and a full day to recharge a battery from empty to 80\% SoC. The second is direct current (DC) fast charging (hereafter referred to as fast charging), which can replenish a battery from empty to 80\% SoC in approximately one hour \cite{us_department_of_transportation_charger_2025}.

Existing studies on BEV charging infrastructure planning primarily focus on charger locations, capacities, and types, as well as vehicle charging schedules. For electric buses and trucks operating at industrial sites, vehicles are typically recharged during layovers or overnight parking periods. Infrastructure planning therefore optimizes charger capacities and types based on committed trips and vehicle availability, assuming a predefined set of candidate charging locations. These formulations may incorporate single-year or multi-year infrastructure investments, BEV fleet acquisition, and operational costs such as electricity expenses \cite{legault_integrated_2025}. However, when multiple vehicles share charging infrastructure, the problem extends beyond energy management to charging service scheduling or coordination, where charger availability and vehicle waiting times become critical considerations. Ref.\cite{ju_admm-based_2026} developed a mobility-aware coordinated charging framework that jointly optimizes EV charging schedules over complete travel trajectories using a scalable distributed ADMM algorithm. Other studies, including \cite{hu_joint_2022, li_implementation-based_2026}, address these charging interactions in a fleet by incorporating vehicles' waiting times in the objective function and/or constraints.

\subsection{Related works}

Battery truck and bus charging can be viewed as an extension of the classical multi-depot vehicle scheduling problem, in which a set of timetabled trips must be assigned to vehicles while satisfying battery SoC constraints. These problems can be formulated as network models, where nodes represent discretized SoC states and feasible vehicle schedules correspond to network paths. Optimal schedules can then be obtained using shortest-path algorithms \cite{magnanti_network_1984, de_vos_electric_2024}. To jointly optimize charging infrastructure and vehicle scheduling, the resulting path-based formulation can be embedded within a column generation (CG) framework. Rather than enumerating all feasible schedules, CG iteratively generates only the most promising schedules, as identified by their reduced costs using dual information \cite{magnanti_generalized_1976}, thereby substantially improving computational efficiency.

In the BEV charging scheduling, priority rules are widely adopted to mitigate charging congestion and reduce the risk of vehicles reaching critically low SoC levels. Existing priority-based charging strategies typically rank vehicles by battery SoC or charging slack time \cite{kumar_impact_2015}, coordinating access to shared charging resources while improving fleet efficiency. For instance, ref. \cite{jin_optimal_2023} models charging scheduling at an EV battery-swapping station as a Markov decision process (MDP) and establishes the optimality of a less-demand-first priority rule under arbitrary system dynamics. 

\subsection{Main question and contributions}

This paper studies an integrated planning and scheduling problem for the multi-zone BEV charging. We answered the following question: 
\textit{Given that truck operations at industrial sites can be centrally coordinated, how can charging infrastructure and scheduling be jointly optimized for BEV fleets under waiting-time constraints and priority-based charging policies?} Our contributions span both practical applications and methodological developments. First, we develop an integrated optimization framework that jointly determines charging infrastructure locations, capacities, and types, along with charging service schedules. To coordinate charging services, the scheduling component incorporates both waiting-time constraints and priority rules.

Methodologically, in addition to developing a computationally efficient CG procedure, we propose a windowed integer recovery approach that partitions long charging columns into smaller sub-horizons while preserving SoC feasibility. This approach provides greater flexibility in column selection and substantially reduces the number of integer charging-count variables, improving the tractability of the resulting integer optimization problem.

\section{Problem Statement}

\begin{figure}[!h]
    \centering
    \includegraphics[width=3.5in]{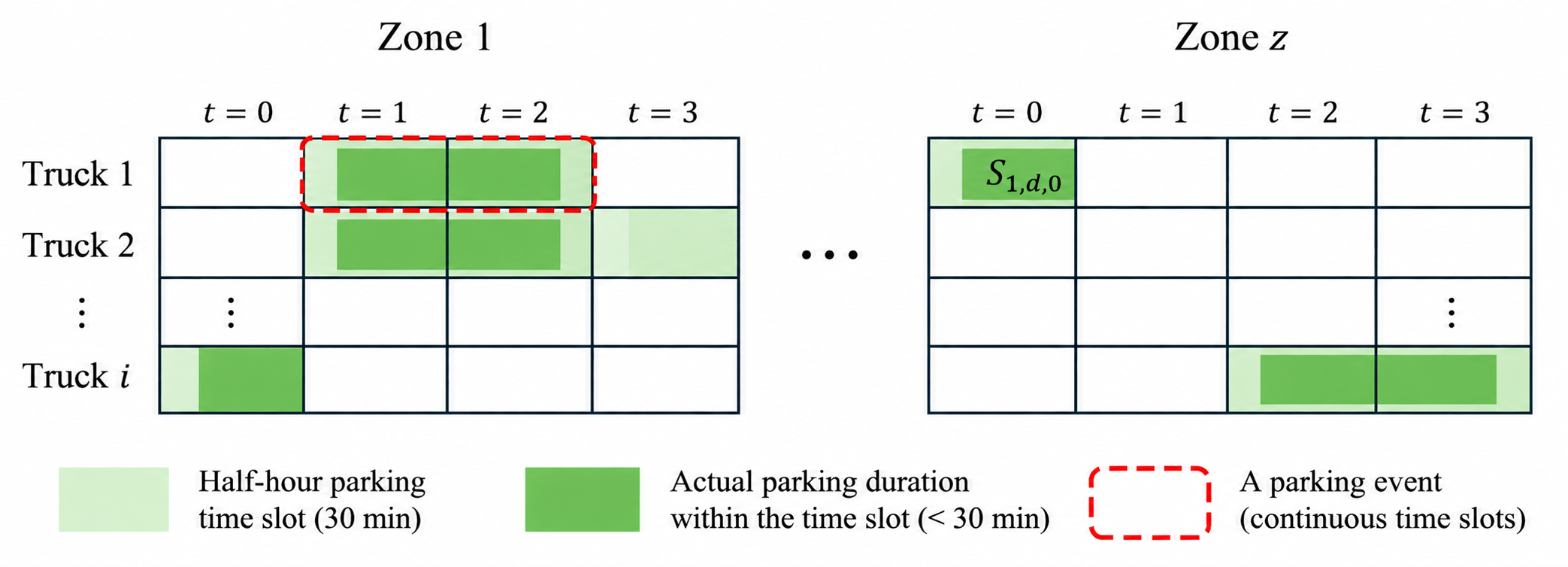}
    \caption{The studied multi-zone charging scheduling problem for an electric truck fleet; at any half-hour dwelling time slot $\mathcal{S}$ shown in light green, a truck can wait, abandon charging, or charge. The charging durations $pp$ are shown in dark green.}
    \label{zone_wise_chart}
\end{figure}

 We consider a fleet of light-duty BEVs operating across multiple charging zones with fixed stop points and the maximum allowed dwelling time at each stop. As shown in Fig. \ref{zone_wise_chart}, a BEV $i \in \mathcal{I}$ can either wait to be charged, abandon charging, or be charged using one of the available charger types $j \in \mathcal{J}$, during its available parking time slots $ \mathcal{S}_{i,d,t}$ at time $t$ on day $d$ at a charging zone $z \in \mathcal{Z}$. A BEV cannot appear in more than one zone at a time. Let the parking duration and energy consumption at each time slot be $\hat{pp}_{i,d,t}$ and $\hat{\rho}_{i,d,t}$. We could formulate a multi-zone charging scheduling and planning problem as follows,

\begin{align}
(\mathcal{M})\quad  &\min_{x, y} \{\sum_{z}\sum_{j\in\mathcal{J}} c^{\mathrm{install}}_{j,z} x_{z,j} + c_p \sum_{\substack{i \in \mathcal{I}, d \in \mathcal{D}, \\j \in \mathcal{J}, t \in \mathcal{T}_d}} y_{i,d,t}^j \} \label{obj:second}\\
\text{s.t.} \quad
& \sum_{j \in \mathcal{J}} y_{i,d,t}^j \le 1  \quad  y_{i,d,t}^j \in \{0, 1\} \quad \forall i, d, t \label{const:single_charger}\\
& y_{i,d,t}^j = 0 \quad \forall i, t \notin \mathcal{S} \quad  \forall j \label{const:parking_window} 
\end{align}

\begin{align}
& b_{i,d_0,t_0}  = b_{i,d_e,t_e} \label{const:battery_cycle} \\
& b_{i,d,t} E_i  - b_{i,d,t-1} E_i  - \hat{p}^{ch}_{i,d,t} + \hat{\rho}_{i,d,t}  = 0 \label{const:energy_balance} \\
& \hat{p}^{ch}_{i,d,t} \le \sum_{j \in \mathcal{J}} \eta^j  P^j \cdot y_{i,d,t}^j \cdot \hat{pp}_{i,d,t}  \label{const:max_charging_limit} \\
& b_{i,d,t} \in [\text{SoC}^{\min}, \text{SoC}^{max}]  \label{const:soc_range} \\
&\sum_{i \in \mathcal{I}} y_{i,d,t}^j \mathbb{I}\{\text{$i, z, t, d$}\} \leq x_{z,j} \label{const:minimize_charger} \quad \forall z \in \mathcal{Z}
\end{align}

The objective function minimizes charging infrastructure investments and the total number of charging time slots. Constraint~\eqref{const:single_charger} ensures that a truck is assigned to at most one charger type at any time, as a binary variable $y_{i,d,t}^j$. Constraint~\eqref{const:parking_window} enforces that charging can only occur during available parking windows. The condition (\ref{const:battery_cycle}) imposes a cyclic boundary on the battery SoC. The battery energy-balance constraint (\ref{const:energy_balance}) links consecutive SoC states through the charged energy and energy consumption. Constraint (\ref{const:max_charging_limit}) limits the maximum charging power based on the charging duration $\hat{pp}$ and charger power capacity $P^j$. Constraint (\ref{const:soc_range}) regulates the upper and lower SoC bounds. Constraint (\ref{const:minimize_charger}) models that the number of trucks concurrently charged with type \( j \) cannot exceed the number of available chargers of type \( j \) in zone \( z \) at any time.

\section{Time-expanded network design for scheduling}
\label{sec:time_expanded_network}

\begin{figure}[!h]
    \centering
    \includegraphics[width=\linewidth]{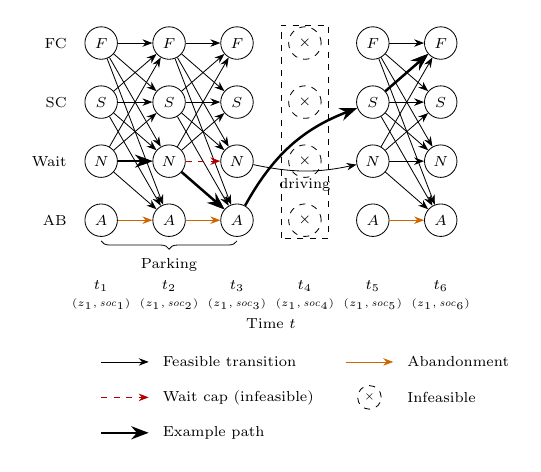}
    \caption{Time-expanded scheduler graph illustrating the feasible state transitions over discrete time, including parking, waiting, abandonment continuation, and infeasible driving periods of a single truck. Each truck has a unique zone and SoC at time $t$. The highlighted schedule shows one example trajectory through the graph, while dashed red transitions and crossed nodes mark infeasible actions or states.}
    \label{fig:time_expanded_network}
\end{figure}

 We created a time-expanded network for each truck $i\in \mathcal{I}$  with $\mathcal{N}$ nodes and $\mathcal{G}$ arcs, $\mathcal{V} = (\mathcal{N}, \mathcal{G})$. As shown in Fig. \ref{fig:time_expanded_network}, each node $(j,t,d)$ represents a charging decision at time $t$ on day $d$, where $j$ denotes four choices: fast charging (FC), slow charging (SC), waiting (Wait), and abandonment (AB). From a Wait, FC, or SC node, a truck may transit freely to any of the four decisions at the next time step, subject to parking and charging-infrastructure feasibility.

The network also incorporates the abandonment mechanism to capture realistic charging behavior. If a truck waits continuously in the same parking zone for longer than a specified threshold without charging, it abandons the charging opportunity. It is subsequently prohibited from returning to charging nodes within that zone. The network could also include overnight charging zones or fast-charging usage, as detailed in Appendix \ref{waiting_time_and_fast_charging}.

\subsection{Scheduling from the time-expanded network}

As shown in Fig. \ref{fig:time_expanded_network}, we treat time slots when a truck is driving as infeasible nodes and exclude them from the set of feasible charging schedules. To facilitate the subsequent integer recovery, we impose an energy-slack constraint that allows the terminal SoC to differ from the initial SoC by at most $\epsilon_g = 20\%$. Each truck starts with an initial SoC, denoted by $b_{i,d_0,t_0}$, and traverses a sequence of feasible nodes, where edge weights represent either positive energy gains from charging or negative energy consumption due to driving. The path terminates at the final SoC, $b_{i,d_e,t_e}$. To ensure schedule feasibility under varying initial battery conditions, we generate multiple candidate schedules for each truck by considering different initial SoC levels, indexed by $k_i \in \mathcal{K}$, until we obtain a feasible schedule.

\subsection{Node labels to enable the SoC-based priority rule}

We labeled each node using five attributes. This enables us to select the dominated schedules and facilitate the SoC-based priority rule. For each truck $i$, the label associated with node $n$ is defined as,
\begin{equation}
\ell_{i,n}
=
\left(
b_{i,n},
w_{i,n},
z_{i,n},
\theta^{L}_{i,n},
\theta^{H}_{i,n}
\right),
\end{equation}
where $b_{i,n}$ denotes the battery SoC, $w_{i,n}$ is the accumulated waiting time, $z_{i,n}$ is the current zone, $\theta^{L}_{i,n}$ is the low-waiting indicator, and $\theta^{H}_{i,n}$ is the high-charging indicator. The indicator variables are defined as,
\begin{align}
\theta^{L}_{i,n}
&=
\mathbb{I}
\left\{
w_{i,n}>0,\;
b_{i,n}<0.3
\right\},
\\
\theta^{H}_{i,n}
&=
\mathbb{I}
\left\{
y_{i,n}=1,\;
b_{i,n}>0.8
\right\},
\end{align}
where $\mathbb{I}\{\cdot\}$ denotes the indicator function and
$x^{\mathrm{chg}}_{i,n}$ is a binary variable equal to one if truck $i$
is charging at node $n$, and zero otherwise.

\section{CG formulation with uncertain waiting time}

To incorporate the feasible scheduling of individual trucks into charging facility design, we begin with a restricted master problem (RMP) over a subset of feasible schedules for each truck, $k_i\in\mathcal{K}_i$ across zones $z\in\mathcal{Z}$, time periods $t\in\mathcal{T}$, and days $d\in\mathcal{D}$. The RMP is formulated as follows:

\begin{align}
\min_{x,\lambda}\quad
& \sum_{z}\sum_{j\in\mathcal{J}} c^{\mathrm{install}}_{z, j} x_{z,j}
+ c_p \sum_{i}\sum_{k\in\mathcal{K}_i}
q_{i,k}\lambda_{i,k}
\label{tab:objective_function}
\\
\text{s.t.}\quad
& \sum_{k\in\mathcal{K}_i} \lambda_{i,k} = 1,
\quad \forall i,
\label{single_path}
\\
& \sum_{i\in\mathcal{I}_{z,d,t}}
\sum_{k\in\mathcal{K}_i}
\bar y_{i,k,d,t}^{j}\lambda_{i,k}
\le x_{z,j},
\quad \forall z,d,t,j,
\label{tab:infrastructure_limitation}
\\
& \sum_{i\in\mathcal{I}_{z,d,t}}
\sum_{k\in\mathcal{K}_i}
W_{i,k}\lambda_{i,k}
\le \bar{W},
\quad \forall i, k,
\label{tab:waiting_time_limitation}
\\
& x_{z,j} \in \mathbb{Z}_{+},
\quad \forall z,j,
\label{tab:integer_constraint_1}
\\
& \lambda_{i,k} \in \{0,1\},
\quad \forall i,\ k\in\mathcal{K}_i.
\label{tab:integer_constraint_2}
\end{align}

where the objective function (\ref{tab:objective_function}) optimizes the charging infrastructure based on the generated schedules. The variable $q_{i,k}$ is defined as the total sum of all scheduled time slots over the optimization horizon for truck $i$ on the path $k$:
$q_{i,k}
:=
\sum_{d \in \mathcal{D}}
\sum_{t \in \mathcal{T}}
\sum_{j \in \mathcal{J}}
\bar y^{j}_{i,k,d,t}$, where the scheduling $y^{j}_{i,k,d,t}$ is generated from the time-expanded network. Constraint (\ref{single_path}) ensures that for each truck $i$, only one path from the set $k \in \mathcal{K}$ is selected for scheduling. Constraints (\ref{tab:infrastructure_limitation}) and (\ref{tab:waiting_time_limitation}) restrict charging infrastructure $x_{z,j} \in \mathbb{Z}_{+}$ and waiting time $\bar{W}$ meet the charging demand and the waiting time limit.

We also incorporate an SoC-based priority rule into the fleet operation by constraints (\ref{tab: low_charging_1}) - (\ref{tab:low_charging_2}). Under this rule, whenever a low-SoC truck waits for charging service, any high-SoC truck in the same charging zone must relinquish its charging opportunity, allowing the low-SoC truck charging priority. First, we define the total number of low-waiting and high-charging trucks in zone $z$ at time $t$ across all the selected schedules. 

\begin{align}
N^{LW}_{z, t} :=
\sum_k\sum_i
\theta^{L}_{i,k,z,t}\lambda_{i, k},
&&\forall i, z, t, k
\label{tab: low_charging_1}
\end{align}

\begin{align}
N^{HC}_{z, t} :=
\sum_k\sum_i
\theta^{H}_{i,k,z,t}\lambda_{i, k},
&&\forall i, z, t, k
\label{tab: low_charging_1}
\end{align}

We define an auxiliary binary variable $ g _ {z, t} $ to indicate whether at least one low-charging truck is waiting at zone $z$ at time $t$,

\begin{align}
N^{LW}_{z, t}
\leq 
H_{z, t}g_{z, t},
&&\forall z, t,\\
N^{HC}_{z, t}
\leq 
H_{z, t}(1-g_{z, t}),
&&\forall z, t, \\
g_{z, t} \in \{0, 1\}
&&\forall z, t, 
\label{tab:low_charging_2}
\end{align}

where the known parameter $H_{z, t}$ is the total number of trucks at zone $z$ in time $t$ across all the selected scheduling. 

\subsection{Linear relaxation on the RMP and dual variables}
We first apply linear relaxation to the RMP and set the dual variables,
\begin{align}
\min_{x,\lambda}\quad
& \sum_{z}\sum_{j\in\mathcal{J}}
c^{\mathrm{install}}_{z, j}x_{z,j}
+ c_p\sum_i\sum_{k\in\mathcal{K}_i}
q_{i,k}\lambda_{i,k}
\\
\text{s.t.}\quad
& \sum_{k\in\mathcal{K}_i}\lambda_{i,k}=1,
\quad \forall i,
\quad [\alpha_i]
\\
& \sum_{i\in\mathcal{I}_{z,d,t}}
  \sum_{k\in\mathcal{K}_i}
  \bar y_{i,k,d,t}^{j}\lambda_{i,k}
  \le x_{z,j},
\quad \forall z,d,t,j, \\ \nonumber
&\quad [\beta_{z,d,t,j}\le0]
\\
& \sum_{i\in\mathcal{I}}\sum_{k\in\mathcal{K}_i}
W_{i,k}\lambda_{i,k}
\le \bar{W},
\quad [\eta\le0]
\\
&N^{LW}_{z, t}
\leq 
H_{z, t}g_{z, t}
\quad \forall z, t, \quad [\underline{\chi}_{z,t} \le 0]\\
& 
N^{HC}_{z, t}
\leq 
H_{z, t}(1-g_{z, t})
\quad \forall z, t, \quad [\overline{\chi}_{z, t}\le0]\\
& \lambda_{i,k}\le1,
\quad \forall i,\ k\in\mathcal{K}_i,
\quad [\gamma_{i,k}\le0]
\\
& x_{z,j}\ge0,
\quad \forall z,j, \quad  \lambda_{i,k}\ge0,
\quad \forall i,\ k\in\mathcal{K}_i \\
& 0 \leq g_{z,t} \leq 1,
\quad \forall z,t
\end{align}

Then, the dual problem of the relaxed RMP is as follows, 

\begin{align}
\max_{\substack{\alpha,\beta,\eta, \\\overline{\chi},\underline{\chi}, \gamma}}\quad
& \sum_{i}\alpha_i
+\bar{W}\eta +\sum_{z,t}H_{z,t}g_{z,t}\underline{\chi}_{z,t} \\ \nonumber
& +\sum_{z,t}H_{z,t}(1-g_{z,t})\overline{\chi}_{z,t}
+\sum_i\sum_{k\in\mathcal K_i}\gamma_{i,k} 
\end{align}

\begin{align}
\text{s.t.}\quad
&c_pq_{i,k}
-\alpha_i
-\sum_{z,d,t,j}
\bar y^{j}_{i,k,d,t}\beta_{z,d,t,j}
-\eta W_{i,k} \label{price_problem_constraints} \\ \nonumber
&
\qquad
-\sum_{z,t}
\theta^{H}_{i,k,z,t}\underline{\chi}_{z,t}
-\sum_{z,t}
\theta^{L}_{i,k,z,t}\overline{\chi}_{z,t}
-\gamma_{i,k}
\ge0, 
\qquad \\ 
&H_{z,t}
\left(
\overline{\chi}_{z,t}
-
\underline{\chi}_{z,t}
\right)
\ge0,
\qquad
\forall z,\;
t,
\label{dual_g}
\\
& -\sum_{d,t}\beta_{z,d,t,j}
\le c^{\mathrm{install}}_{j,z}, \quad \forall z,j,
\\
& \alpha_i\in\mathbb{R}, \quad \forall i,
\\
& \beta_{z,d,t,j}\le0, \quad \forall z,d,t,j,
\\
&\underline{\chi}_{z,t}\le0,
\qquad
\forall z,t,
\\
&
\overline{\chi}_{z,t}\le0,
\qquad
\forall z,t,
\\
&
\gamma_{i,k}\le0,
\qquad
\forall i,\ k\in\mathcal K_i,
\end{align}

We could observe that a truck schedule needs to be added if and only if constraint (\ref{price_problem_constraints}) is violated, that is,

\begin{align}
c_pq_{i,k}
&-\alpha_i
-\sum_{z,d,t,j}
\bar y^{j}_{i,k,d,t}\beta_{z,d,t,j}
-\eta W_{i,k}  \nonumber \\  
&
-\sum_{z,t}
\theta^{H}_{i,k,z,t}\underline{\chi}_{z,t}
-\sum_{z,t}
\theta^{L}_{i,k,z,t}\overline{\chi}_{z,t}
-\gamma_{i,k}
<0,
\end{align}

This could formulate a pricing problem to find the violation schedule (i.e, the schedule that has not included in the RMP) as follows,

\begin{equation}
\begin{aligned}
\min_{\substack{k:\,\mathrm{feasible}\\
                q_{i,k}> t_{\mathrm{res}}}}
\quad
&
\{c_p q_{i,k}
-\alpha_i^{*}
-\sum_{\substack{z,d,t,j:\\ i\in\mathcal I_{z,d,t}}}
\beta^{*}_{z,d,t,j}\,
y^{j}_{i,k,d,t}
-\eta^{*}W_{i,k}
\\
&
-\sum_{z,t}
\theta^{H}_{i,k,z,t}\,
\underline{\chi}^{*}_{z,t}
-\sum_{z,t}
\theta^{L}_{i,k,z,t}\,
\overline{\chi}^{*}_{z,t}
-\gamma_{i,k} \}
\end{aligned}
\label{shortest_path}
\end{equation}

\begin{algorithm}[!h]
\caption{Improved CG with windowed integer recovery}
\label{alg:column_generation}
\begin{algorithmic}[1]

\Require
    Truck set $\mathcal{I}$, time-expanded networks
    $\mathcal{V} = (\mathcal{N}, \mathcal{G})$,
    waiting-time limits, SoC constraints, and threshold $t_{\mathrm{res}}$
\Ensure
    Charging infrastructure and truck schedules

\State Construct a time-expanded network for each truck $i \in \mathcal{I}$
\State Generate an initial feasible path set $\mathcal{K}_i$ for each truck
\State Initialize $\mathcal{K} \gets \{\mathcal{K}_i\}_{i \in \mathcal{I}}$

\Repeat
    \State Solve linear relaxation of the RMP
    \State Obtain the optimal value of dual variables
    $(\alpha^*, \beta^*, \eta^*, \overline{\chi}^*, \underline{\chi}^*)$
    \State $\mathrm{NewPath} \gets \mathrm{false}$

    \For{each truck $i \in \mathcal{I}$}
        \State Solve the shortest-path pricing problem
        (\ref{shortest_path})
        \If{the reduced cost of $k^*$ is negative}
            \State Add $k^*$ to $\mathcal{K}_i$
            \State $\mathrm{NewPath} \gets \mathrm{true}$
        \EndIf
    \EndFor

\Until{
    $\displaystyle
    \max_{\tau=r-4,\ldots,r}
    \left|
        \bar{c}_{\min}^{(\tau)}
        -
        \bar{c}_{\min}^{(\tau-1)}
    \right|
    \leq \epsilon$
    \textbf{ and }
    $\Delta N_{\mathrm{path}}^{(\tau)}
    \leq \epsilon_{\mathrm{path}}$
    for five consecutive iterations
}

\State Impose the windowed integer constraints
(\ref{tab:low_charging_2}),
(\ref{windowed_integer_recovery_1}), and
(\ref{windowed_integer_recovery_2})
on the converged LP, and resolve.

\If{all resulting columns are feasible}
    \State \Return Optimal infrastructure and charging schedules
\Else
    \State Reprice the schedules of infeasible trucks
\EndIf

\end{algorithmic}
\end{algorithm}

where the tuple $(\alpha^*, \beta^*, \eta^*, \overline{\chi}^*, \underline{\chi}^*)$ denotes an optimal solution to the dual of the relaxed RMP. If the pricing problem identifies a schedule with a negative reduced cost, it is added to the RMP, and the master problem is re-optimized. The pricing problem can be viewed as a resource-constrained shortest-path problem with waiting-time and SoC constraints, where the dual variables $\beta_{z,d,t,j}$ are incorporated into the edge costs of the time-expanded network. 

We solve the pricing problem using a forward DP algorithm with label dominance \cite{jacquillat_subpath-based_2026}. As the algorithm traverses the time-expanded network, it discards a partial schedule whenever another label dominates it by having both a lower cumulative charging cost and a higher battery SoC. This two-dimensional Pareto-dominance criterion substantially reduces the number of retained labels, thereby improving the computational efficiency of the pricing algorithm. Furthermore, a residual-time threshold, $t_{\mathrm{res}}$, ensures that sufficient charging time remains to satisfy the vehicle's energy demand, thereby guaranteeing schedule feasibility.

\subsection{Improved integer recovery with windowed columns}

At a long-horizon planning scale, directly solving the integer master problem after CG required substantially more chargers than the LP relaxation. The main limitation was that each truck had to commit to a single whole-horizon schedule, preventing schedule adjustments over time. In practice, however, charging schedules can be recombined across different periods, provided that SoC continuity is preserved at the window boundaries. To restore the temporal flexibility, the planning horizon is partitioned into a set of windows
$\mathcal{W}$. Instead of selecting a single schedule for truck $i$ over the entire horizon, the master problem selects one existing column in each window:

\begin{align}
\lambda_{i,k,w} &\in \{0,1\},
&& \forall i\in\mathcal{I},\; k\in\mathcal{K}_i,\; w\in\mathcal{W},\label{windowed_integer_recovery_1}\\
\sum_{k\in\mathcal{K}_i}\lambda_{i,k,w} &= 1,
&& \forall i\in\mathcal{I},\; w\in\mathcal{W}. \label{windowed_integer_recovery_2}
\end{align}

which ensures that a single infrastructure plan supports the entire planning horizon. Let $S^{\mathrm{end}}_{i,k,w}$ and
$S^{\mathrm{start}}_{i,k,w+1}$ denote the SoC
at the end and beginning of consecutive windows, respectively,
obtained directly from the corresponding priced columns. The
following SoC continuity constraint is imposed,

\begin{equation}
\left|
b^{\mathrm{end}}_{i,k,w}
-
b^{\mathrm{start}}_{i,k',w+1}
\right|
\le
\epsilon_w,
\quad
\forall i,\; w=1,\ldots,|\mathcal{W}|-1,
\end{equation}

where the constraint is enforced for the selected pair of columns
$(k,k')$ in consecutive windows. In addition, a cyclic horizon
condition is imposed:

\begin{equation}
\left|
b^{\mathrm{end}}_{i,|\mathcal{W}|}
-
b_i^{0}
\right|
\le
\epsilon_g,
\qquad
\forall i\in\mathcal{I},
\label{soc_return}
\end{equation}

Constraint (\ref{soc_return}) requires the final SoC to approximately return to the initial SoC. This windowed reformulation implicitly generates exponentially many feasible long-horizon schedules by recombining existing columns with SoC continuity. Algorithm~1 summarizes the overall procedure. The CG loop terminates when it reaches the maximum number of iterations or when the absolute change in the number of added columns is less than five over three consecutive iterations.

\section{Case Study}

We applied our model to an open-pit mining site with over 200 light-duty trucks in operation, where we identified eight charging points. Each truck is equipped with 100 kWh of battery capacity. We consider a Level 2 AC slow charger and a DC fast charger, as presented in Table I.

\begin{table}[h!]
\centering
\caption{Technical parameters of slow and fast chargers}
\begin{tabular}{l c c}
\hline
\textbf{Specifications} & \textbf{Slow chargers} & \textbf{Fast chargers} \\
\hline
Capital costs (\$/charger) & 1,500 \cite{ford_ford_2025} & 38,000 \cite{primecomtech_primecomtech_2025} \\
Maximum charging rates (kW) & 11.2 & 150 \\
SoC ranges & 10--100\% & 10--80\% \\
Charging efficiency & 90\% & 95\% \\
\hline
\end{tabular}
\label{tab:two_charger_comparison_parameters}
\end{table}

\begin{figure}[!h]
    \centering
    \includegraphics[width=0.95\linewidth]{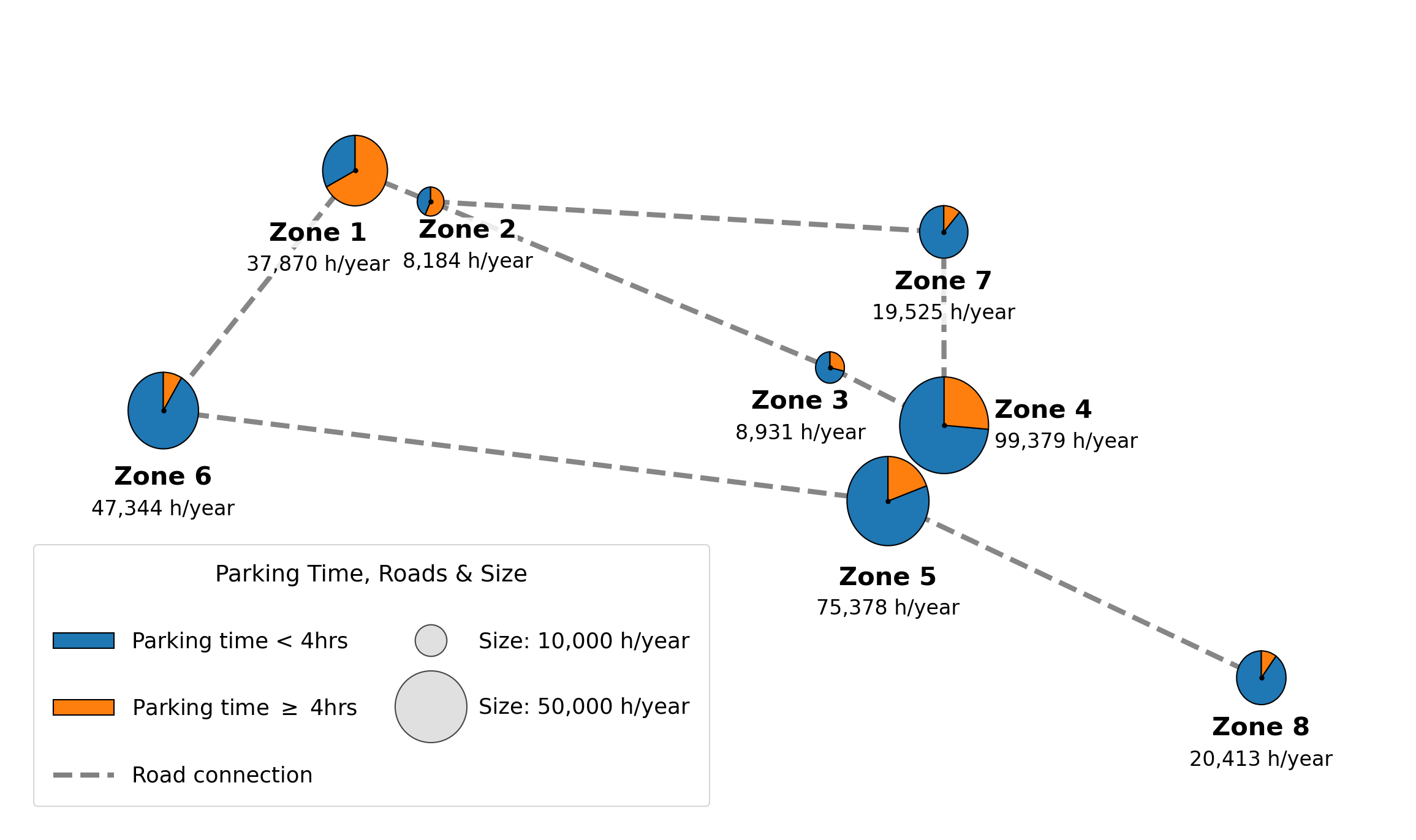}
    \caption{Eight charging zones and the road network connecting them (shown as gray dashed lines). The pie charts illustrate the distribution of long- and short-duration parking events across the eight charging zones.}
    \label{transportation_network}
\end{figure}

We used GPS records from 189 light-duty trucks at the industrial site over one year to observe each truck's dwelling time. Fig. \ref{transportation_network} shows the fleet's dwelling time ($\times$ 1,000 hours) across eight charging points in the transportation network, including short parking durations under 4 hours and long parking durations over 4 hours, along with the annual number of trucks stopping at each zone. Zones 1 (roadhouse) and 4 (equipment maintenance) account for a large share of long-duration time (over 4 hours), so we set these two zones as the overnight zones. We selected 39 representative days from one year of parking and energy consumption data of 189 trucks, and the detailed data processing is in ref. \cite{ding_decision-dependent_2026}.

\subsection{Waiting time constraint and priority rules}

We consider four scenarios to examine the effects of waiting-time constraints and priority rules. Scenario (a) is the no-limit benchmark with neither waiting-time constraints nor priority rules. In Scenario (b), each truck's continuous parking duration is restricted to no more than one hour. Scenario (c) incorporates the proposed priority rule while imposing no waiting-time constraint. The no-limit benchmark results in a total fleet waiting time of $W_0=13{,}786.0$ hours over the 39-day planning horizon. Based on this benchmark, Scenario (d) imposes a fleet-level waiting-time limit of $0.9W_0$, corresponding to a 10\% reduction from the benchmark total waiting time.

\begin{table}[htbp]
  \centering
  \caption{Charging infrastructure and fleet waiting time under the four
  scenarios over the 39-day planning horizon. SC and FC denote slow and fast
  charging; time slots are half-hour steps summed over all trucks.}
  \label{tab:scenario-comparison-39day}
  \begin{tabular}{lrrrrrr}
    \toprule
    & \multicolumn{2}{c}{Chargers} & \multicolumn{2}{c}{Time slots} & & Waiting \\
    \cmidrule(lr){2-3} \cmidrule(lr){4-5}
    Scenario & SC & FC & SC & FC & LP obj. & $W /W_o$ \\
    \midrule
    (a)               &  6 & 8 &    122 & 3\,216 & 215\,588.2 & 1.000 \\
    (b) &  7 & 8 &    441 & 3\,317 & 223\,824.0 & 1.037 \\
    (c)            &  6 & 9 &    130 & 3\,201 & 224\,109.9 & 1.025 \\
    (d)  & 18 & 7 & 6\,834 & 3\,437 & 224\,925.5 & 0.783 \\
    \bottomrule
  \end{tabular}
\end{table}

\begin{figure}[h]
    \centering
    \includegraphics[width=3.3in]{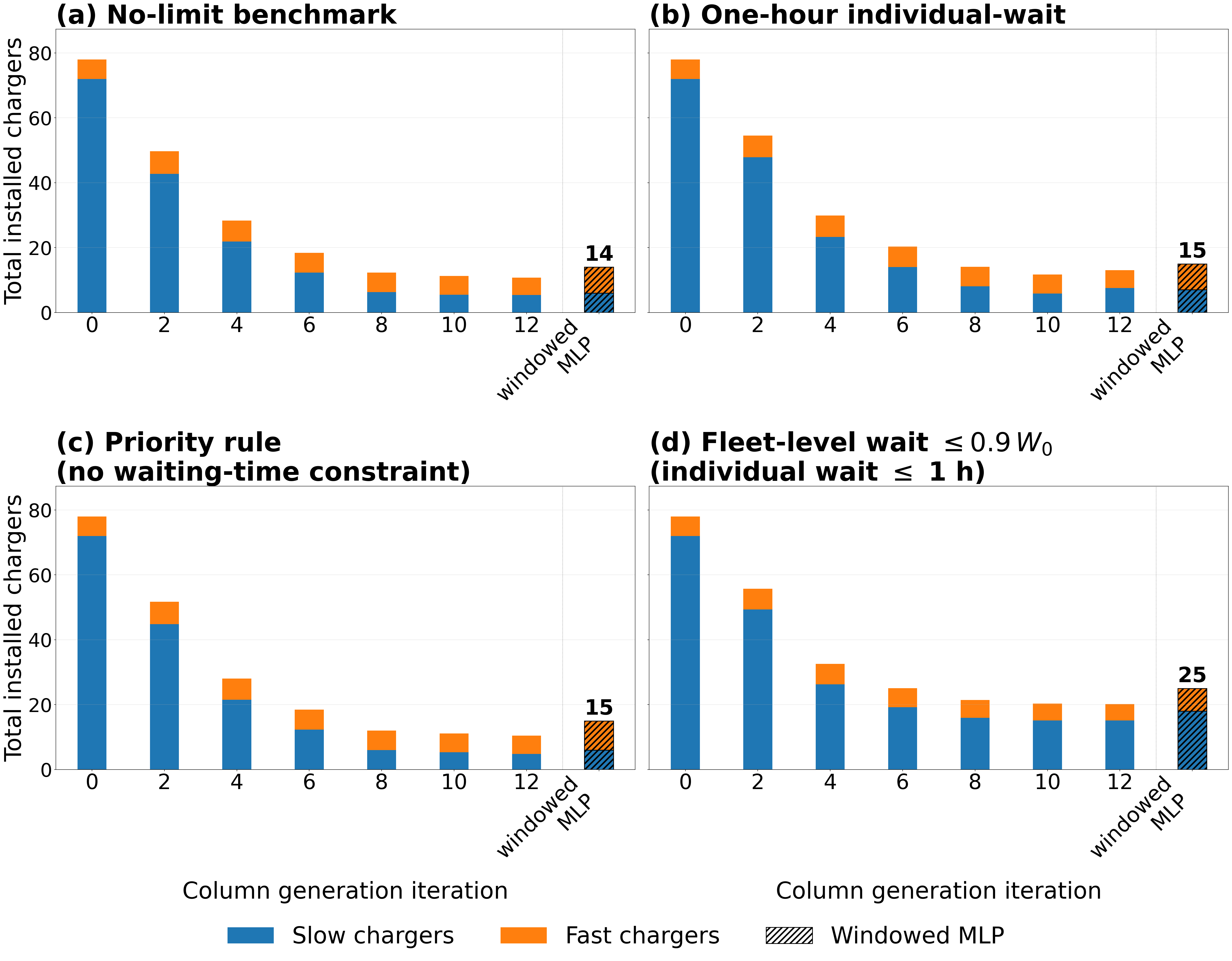}
    \caption{CG convergence of charging infrastructure under four scenarios: (a) no-limit benchmark; (b)individual waiting-time limit $\leq$ 1 hour; (c) priority rules; and (d) individual waiting-time limit $\leq$ 1 hour with fleet-level waiting $\leq 0.9W_0$; The final integer-resolved solution is shown on the left.}
    \label{dominance_charger_stack}
\end{figure}

Fig.~\ref{dominance_charger_stack} illustrates the CG convergence process across four waiting-time scenarios, while Table~\ref{tab:scenario-comparison-39day} summarizes the corresponding full-fleet integer-recovered solutions over the 39-day planning horizon, including slow and fast charger counts, slow and fast time slots, and the total waiting time across the fleet normalized by the benchmark case. All scenarios are initialized with an RMP based on 39-day MIP-based schedule, which assumes that each truck waits for half an hour when a charger is not immediately available. This initialization results in a total fleet waiting time of $33{,}440.5$ hours over 39 days.

The CG procedure incorporates individual and/or fleet-level waiting-time constraints and optimizes charging and waiting arrangements through the pricing problem. Scenarios (a)--(d) converge within 12 iterations while achieving substantially lower infrastructure costs and improved fleet-level waiting-time outcomes. The total number of columns generated ranges 1{,}851 to 2{,}055 in four cases, equivalent to around 10 schedules for each truck. As individual or fleet-level waiting-time constraints become more restrictive, the number of chargers required in the final integer-recovered solutions increases. Imposing individual waiting-time limits or introducing the priority rule increase the total fleet waiting time relative to the no-limit benchmark, while reducing the waiting time of the whole fleet increases the charger count. This reflects the trade-off between charging-resource requirements and waiting-time management.

\subsection{Zone-wise charger installation}
\label{charging_concurrent}
\begin{figure}[h]
    \centering
    \includegraphics[width=3in]{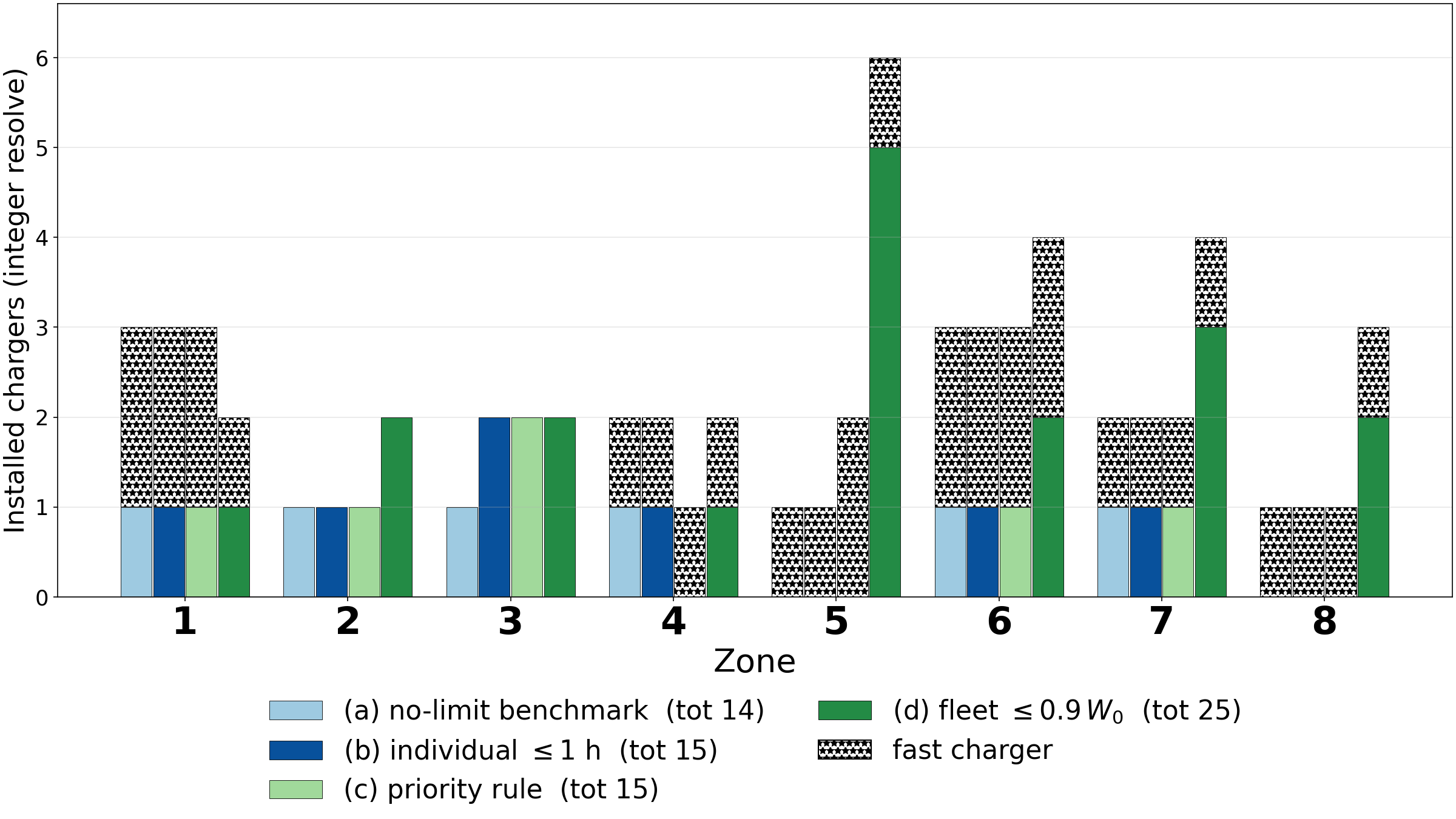}
        \caption{Zone-wise installed chargers (windowed integer recovery) for (a) no-limit benchmark, (b) one-hour individual waiting time limit, (c) the priority rule, and (d) a one-hour individual limit and fleet waiting time $\leq 0.9 W_o$}
    \label{Zone-wise_installed_charging_infrastructure}
\end{figure}

\begin{figure}[h]
    \centering
    \includegraphics[width=3.5in]{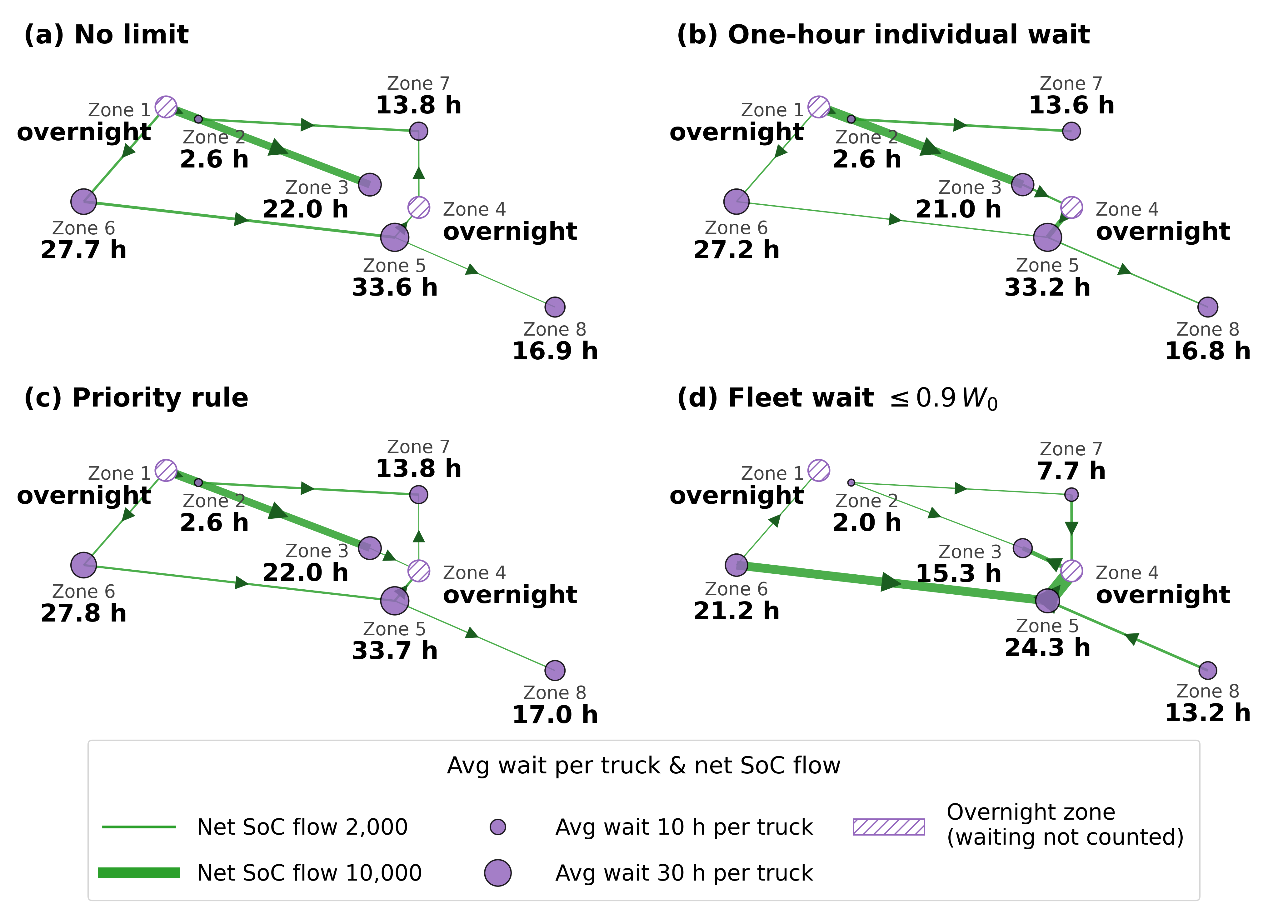}
        \caption{Average waiting time per truck at the eight charging zones and inter-zone truck energy flows under four scenarios: (a) no-limit benchmark, (b) one-hour individual waiting-time limit, (c) SoC-based priority rule, and (d) one-hour individual waiting-time limit with fleet-wide waiting time \(\leq 0.9W_o\). Zones~1 and~4 are overnight charging zones, where waiting time is not counted; these zones are represented by white patterned circles.}
    \label{charging_concurrent_2}
\end{figure}

 We investigate zone-wise charger installations under four scheduling scenarios. Fig.~\ref{Zone-wise_installed_charging_infrastructure} presents zone-wise charger installation. In scenarios including individual or fleet-wise waiting time limits, slow and fast charger counts increase, especially in zones 5-8. Fig.~\ref{charging_concurrent_2} illustrates truck waiting locations and inter-zone energy flows under the four charging scenarios. Appendix \ref{tab:Reproducibility} presents the detailed scheduling information for each Scenario. Each dot represents the average waiting time per truck at a charging zone, computed as the total waiting time recorded by the model divided by the number of trucks parked at that zone over the 39-day horizon. Each line represents the net battery energy flow along a road segment, calculated by aggregating battery energy carried by trucks leaving each zone, routing these flows along the shortest road paths, and subtracting the flow in the opposite direction. Zones~1 and~4 are overnight charging zones, where waiting time is not counted.

Without waiting-time limits (Fig.~\ref{charging_concurrent_2}(a)), charging demand is concentrated in Zones~5, 6, and 3, while the dominant energy flow originates from Zone~1 and continues toward Zones~2 and~3. Imposing a one-hour individual waiting-time limit (Fig.~\ref{charging_concurrent_2}(b)) reduces average waiting times across all charging zones by approximately one hour. To meet the individual waiting-time constraint, some charging demand shifts from Zone~3 to Zone~4. Applying the SoC-based priority rule (Fig.~\ref{charging_concurrent_2} (c)) yields a waiting-time distribution similar to the benchmark case. However, it changes the energy flow between Zones~3 and~4, as high-SoC trucks that would otherwise charge in Zones~3 and~5 defer charging until they reach Zone~4.

In contrast, introducing the fleet-level waiting-time budget (Fig.~\ref{charging_concurrent_2}(d)) reduces average waiting times by 22–44\% at every charging zone where waiting is counted. For example, average waiting decreases from 33.6 to 24.3~hours in Zone~5, from 27.7 to 21.2~hours in Zone~6, and from 13.8 to 7.7~hours in Zone~7. The charging pattern also changes substantially. After installing five additional slow chargers in Zone~5, the dominant energy flow shifts to the Zone~6-to-5-to-4 corridor, while the dominant flow in the benchmark case from Zone~1 to Zone~3 largely disappears.

In contrast, introducing the fleet-level waiting-time budget (Fig.~\ref{charging_concurrent_2}(d)) reduces average waiting times by 22--44\% at every charging zone where waiting is counted. For example, average waiting decreases from 33.6 to 24.3~hours in Zone~5, from 27.7 to 21.2~hours in Zone~6, and from 13.8 to 7.7~hours in Zone~7. The charging pattern also changes substantially. After installing five additional slow chargers in Zone~5, the dominant energy flow shifts to the Zone~6 to 5 to 4 corridor, while the dominant flow in the benchmark case from Zone~1 to Zone~3 largely disappears.

\subsection{Computational Scalability}
\label{tab:optimality}

To investigate computational scalability of the pricing problem, we benchmark the constrained-forward DP with dominance pruning against DP without pruning and Dijkstra's algorithm. 

\begin{table}[!h]
\centering
\caption{Computational time for the resource-constrained shortest-path problem for a single truck under three horizons. ``$>$180\,s'' denotes the method did not return within the 180\,s timeout; \textit{infeasible} denotes IF as no feasible path.}
\label{tab:shortest_path_runtime}
\begin{tabular}{lccc}
\toprule
\textbf{Method}
& \textbf{10 days}
& \textbf{20 days}
& \textbf{39 days} \\
\midrule
DP + dominance
& 0.22\,s & 0.63\,s & 1.18\,s \\
DP
& 56.64\,s (IF) & 139.48\,s (IF) & $>$180\,s \\
Dijkstra's algorithm
& $>$180\,s & $>$180\,s & $>$180\,s \\
\bottomrule
\end{tabular}
\end{table}

Table~\ref{tab:shortest_path_runtime} reports the computational time to solve the shortest-path problem for a single truck under three planning horizons. The heuristic DP is faster than Dijkstra’s algorithm because it discards schedules across time, but it may eliminate feasible schedules and produce infeasible solutions. Incorporating dominance labels lets the DP prune high-cost dominated schedules early, substantially reducing computation time (by more than two orders of magnitude) while preserving feasibility.

All experiments were conducted on an Apple M1 Pro with 14 GB of memory. The proposed CG algorithm converges within 12 iterations in about 29.2 minutes, with the final integer RMP solved in an additional 22.2 minutes, for a total solution time under one hour. As the pricing problems for individual trucks are independent and each is solved in less than 30 seconds, they can be fully parallelized, reducing the fleet-wide scheduling time for the 39-day planning horizon to under 30 minutes.

\subsection{Improved LP optimality}

We compared LP optimality gaps for two integer recovery strategies: un-windowed and windowed. The LP optimality gap is defined as $
\frac{z_{\mathrm{MIP}}-z_{\mathrm{LP}}}{z_{\mathrm{MIP}}}\times100\%$,
where $z_{\mathrm{LP}}$ and $z_{\mathrm{MIP}}$ denote the objective values of the LP relaxation and the recovered MIP solution, respectively.  

\begin{table}[htbp]
\centering
\caption{Comparison of LP optimality gaps for un-windowed and windowed integer recovery.}
\label{tab:lp-optimality-gap}
\resizebox{\columnwidth}{!}{
\begin{tabular}{c ccc ccc}
\toprule
& \multicolumn{3}{c}{\textbf{Unwindowed}}
& \multicolumn{3}{c}{\textbf{Windowed}}\\
\cmidrule(lr){2-4}
\cmidrule(lr){5-7}
Cases
& Chargers
& $z_{\mathrm{MIP}}$
& LP Gap
& Chargers
& $z_{\mathrm{MIP}}$
& LP Gap ($\Delta$ LP Gap)\\
\midrule
(a)
& 53
& 351,577
& 38.68\%
& \textbf{14} ($-39$)
& 316,338
& \textbf{31.85\%} ($-6.83\%$)\\

(b)
& 69
& 353,411
& 36.67\%
& \textbf{15} ($-54$)
& 318,258
& \textbf{29.67\%} ($-7.00\%$)\\

(c)
& 55
& 355,990
& 37.04\%
& \textbf{15} ($-40$)
& 354,331
& \textbf{36.75\%} ($-0.29\%$)\\

(d)
& 30
& 348,926
& 35.53\%
& \textbf{25} ($-5$)
& 303,271
& \textbf{25.83\%} ($-9.70\%$)\\
\bottomrule
\end{tabular}
}
\end{table}

Table~\ref{tab:lp-optimality-gap} shows that the proposed windowed integer recovery consistently outperforms the conventional unwindowed approach. The LP optimality gap decreases by 0.29$\%$–9.70$\%$, while the required number of chargers drops substantially in four test cases. These results show that introducing temporal flexibility through windowed schedule recombination effectively mitigates the conservatism of enforcing a single whole-horizon charging schedule for each truck, resulting in significantly tighter integer solutions.

\section{Conclusion and real-world impacts}

This paper proposes an integrated framework for planning charging
infrastructure and scheduling charging for a BEV truck fleet operating across
multiple charging zones. Each truck's charging decisions are modeled on a
time-expanded network that tracks its SoC, its waiting time
and an SoC-based charging priority rule. A CG algorithm, whose
pricing problem is solved by DP with dominance pruning,
jointly determines charger deployment and fleet charging schedules, and a
windowed integer recovery with SoC guarantees converts the resulting column
pool into high-quality integer solutions. Using this framework, we examine how
different waiting-time management strategies, namely individual and
fleet-level waiting-time limits and the proposed priority rule, affect
charging congestion in each zone and the energy flow across the charging
network.

Computational experiments show that the framework solves a large-scale scheduling problem with about 1.5 million integer variables in 30 minutes. In a
case study of 189 light-duty trucks operating across eight zones over a
39-day horizon, one-hour individual waiting limit has little effect on the
required infrastructure (15 vs.\ 14 chargers). A fleet-level waiting budget,
by contrast, raises the requirement to 25 chargers, concentrated in zone~5,
while reducing per-truck waiting time by 22--44\% across zones. The SoC-based
priority rule cuts high-SoC charging events by 44\% at the cost of one
additional charger, without significantly increasing the average waiting time per truck across eight zones. At the final iteration, the proposed windowed integer
recovery narrows the LP optimality gap by up to 10\% relative to
whole-horizon recovery, equivalent to a 5-54 charger-count reduction. Future work will examine how the choice of SoC
thresholds in the priority rule trades off the waiting time against infrastructure cost under
different transportation network conditions.

\section{Appendix}
\label{Appendix}

\subsection{Scheduling with waiting time and fast charging}
\label{waiting_time_and_fast_charging}
We also model truck scheduling by incorporating waiting time and fast-charging usage as follows. 

\textit{(a) Waiting time accumulation:} We track the accumulated waiting time within each parking period. We record the total waiting time of each truck $i$ in the schedule $k$ as $w_{i, k}$. 

\begin{align}
&w_{i,d,t+1} \;=\; w_{i,d,t} 
+ \Delta t \!\left(1 - \sum_{j\in\mathcal{J}} y^j_{i,d,t}\right), \\
& \forall i,d,t \text{ with same-zone successor,} \nonumber
\label{eq:waiting_time}
\end{align}
i.e., $w$ grows by $\Delta t$ only if the truck was \emph{not} charging in the preceding slot. Otherwise, $w$ resets (i.e., $w_{i,d,t} \;=\; 0$).

\textit{(b) Waiting time resets for zone-switching and day-crossing:} The accumulated waiting time resets to zero when the zone of the parking duration changes. However, waiting time accumulates as a day passes. 

\begin{align}
&
\qquad \qquad w_{i,d,t} \;=\; 0, 
&&  \\
&\begin{array}{l} 
\text{if $(i,d,t)$ is not an admissible parking slot;}\\
\text{or if the predecessor admissible slot is in a different zone.} \nonumber
\end{array}
\end{align}

\textit{(c) Overnight charging zone:} Overnight charging zones do not count waiting time, so waiting time does not accumulate in the time slot set $\mathcal{S}^Z$.

\begin{align}
& w_{i,d,t} = 0
&&  \forall i,d,t \in \mathcal{S}^Z \label{special_zones}
\end{align}

\textit{(d) Forbidden fast chargers at high SoC:} BEVs are forbidden to use fast chargers when the SoC is above a threshold.

\subsection{Reproducibility}
\label{tab:Reproducibility}
The detailed scheduling and analysis in four cases can be found at \url{https://github.com/Yifueveding/reproducible_trace}

\bibliographystyle{IEEEtran}
\bibliography{IEEEconference}

\end{document}